\documentclass[conference]{IEEEtran}
\usepackage{cite}
\usepackage{amsmath,amssymb,amsfonts}
\usepackage{algorithm}
\usepackage{algpseudocode}
\usepackage{graphicx}
\usepackage{booktabs}
\usepackage{multirow}
\usepackage{url}
\usepackage{xcolor}
\usepackage{amsmath,amssymb}
\usepackage{graphicx}
\usepackage{placeins}
\usepackage{microtype}
\usepackage{comment}

\begin{document}

\title{Deadline-Aware LLM-Assisted Task Offloading for Multi-access Edge Computing}

\author{
\IEEEauthorblockN{
Danial Shafaie\textsuperscript{\dag},
Masoud Sadeghian\textsuperscript{\S},
Lazaros Liatsas\textsuperscript{*}\\
Angelos Antonopoulos\textsuperscript{*},
Mario García-Lozano\textsuperscript{\ddag},
Elli Kartsakli\textsuperscript{\dag}
}
\IEEEauthorblockA{
\textsuperscript{\dag}Barcelona Supercomputing Center, Barcelona, Spain\\
\textsuperscript{\S}Universitat Pompeu Fabra, Barcelona, Spain\\
\textsuperscript{*}Nearby Computing S.L., Barcelona, Spain\\
\textsuperscript{\ddag}Universitat Politècnica de Catalunya, Barcelona, Spain
}
}

\maketitle

\begin{abstract}

Large language models (LLMs) are emerging as flexible decision modules for complex orchestration tasks and have recently been applied to task offloading in Multi-access edge computing (MEC). However, their inference latency remains a major challenge in delay-constrained systems, where decisions must be generated before the controller deadline. This paper proposes a deadline-aware LLM-assisted task-offloading framework that explicitly incorporates controller response time into the MEC orchestration loop. The framework supports both prompt-only and fine-tuned LLM controllers. A runtime safety layer checks controller deadlines and triggers fallback execution whenever an LLM response is late. To assess deployability, we introduce an on-time response metric that measures whether controller outputs are generated within the required control deadline. Simulation results show that the proposed framework enables LLM-assisted task orchestration without violating control-time constraints, while the fine-tuned controller improves task-level performance and output reliability compared with prompt-only LLM control. The results further demonstrate that fallback usage increases under tighter controller deadlines, allowing the system to preserve timely orchestration even when LLM inference cannot satisfy the control budget.

\end{abstract}


\section{Introduction}

Multi-access edge computing (MEC) enables latency-sensitive mobile applications by offloading computation from resource-constrained mobile devices to nearby edge servers. Offering low latency computing resources, MEC reduces task-completion latency, improves service quality and supports applications whose computational demands exceed the processing capability and energy budget of mobile devices.

A large body of work has studied MEC  offloading through optimization-based algorithms, heuristic policies and learning-based controllers, aiming to optimize latency, energy consumption, or resource utilization \cite{9858872}. 
Related MEC orchestration problems have also considered service and
network-function placement, VNF scheduling, and joint video-bitrate selection and edge caching \cite{10051062,9944619,10305275}.
Although these approaches provide a solid foundation for MEC offloading, they often rely on accurate system models and may become computationally expensive in dynamic and heterogeneous environments.

Recently, large language models (LLMs) have attracted attention as flexible decision modules for wireless networks and edge computing. Unlike conventional neural controllers that operate only on fixed numerical features, LLMs can process structured textual descriptions, follow natural-language instructions and generate formatted decisions. Prior work\cite{song2024llmoffloading} explored task offloading with LLMs in MEC and showed that prompt design can guide LLMs toward latency-oriented offloading decisions. Retrieval-augmented generation has also been investigated for MEC resource allocation, where external knowledge retrieval is combined with LLM reasoning to improve decision quality in dynamic systems \cite{ren2024ragmec}. Other recent studies apply LLMs to digital-twin edge computing, satellite edge computing and wireless resource allocation, indicating the growing interest in LLM-assisted network optimization \cite{wu2026dtllm,sun2026satelliteLLM,noh2025llmrao}. Furthermore, multi-turn reasoning and LLM-enhanced deep reinforcement learning (DRL) have been proposed to improve long-term task-offloading decisions across network scales \cite{yang2026comllm,guo2026ledrl}.

Existing LLM-assisted offloading studies mainly emphasize decision quality, adaptability, or optimization performance. However, most works do not explicitly account for the additional control-decision delay introduced by LLM inference. In a delay-constrained MEC system, an LLM-generated placement decision is useful only if it is produced before the control deadline. Otherwise, even a high-quality decision may become stale and no longer be actionable within the required control loop. Therefore, the central question is not only whether an LLM can suggest effective offloading decisions, but whether these decisions can be generated within the time budget required for MEC orchestration.

In this paper, we propose a deadline-aware LLM-assisted framework for task offloading in MEC systems, explicitly accounting for control-decision deadlines. We introduce a prompt-only LLM controller as a benchmark, where the pretrained LLM receives a structured textual description of the MEC state and generates an offloading action without task-specific training. In addition, we develop a fine-tuned LLM controller trained on Oracle-generated MEC state-action pairs to improve task-specific decision generation and structured-output reliability. Both methods are integrated with the same runtime validation layer, which performs controller-deadline checking and fallback execution, thereby enabling a fair comparison between the prompt-only and fine-tuned LLMs under identical deadline-constrained execution conditions.

To evaluate deadline-aware deployability, we introduce an on-time response metric. Unlike conventional latency or energy metrics, the on-time response rate measures whether the controller output is produced within the allowed control deadline. This metric captures a practical requirement of LLM-assisted MEC orchestration: an action that is high quality but late cannot be executed effectively.

The main contributions of this paper are summarized as follows:
\begin{itemize}
\item We formulate MEC task offloading as a deadline-aware compute-placement
problem that explicitly models controller latency
\item We design a unified LLM framework with runtime
deadline checking and fallback execution

\item We introduce the on-time response rate as a deployability metric for
LLM-based MEC orchestration

\item We evaluate the framework against Greedy and Exact-Oracle baselines
using task- and controller-level metrics
\end{itemize}

The remainder of this paper is organized as follows. Section~II presents the MEC system model and problem formulation. Section~III describes the proposed two-level LLM-assisted offloading framework. Section~IV presents the simulation results and discussion. Section~V concludes the paper and outlines future work.

\section{System Model and Problem Formulation}

\label{sec:system_model}

\subsection{MEC Network and Task Model}

We consider a time-slotted MEC-enabled scenario consisting of a set of \(M\) edge sites, \(\mathcal{E}=\{1,2,\ldots,M\}\), and \(N\) mobile users, \(\mathcal{U}=\{1,2,\ldots,N\}\). Each edge site consists of a base station, as the communication plane and an edge server, as the processing plane. Time is divided into slots indexed by \(t=1,2,\ldots,T\).
For each user $i$, task generation over time is modeled as a Bernoulli process with parameter  \(p_{\mathrm{task}}\) \cite{7572018}. Let \(b_i(t)\in\{0,1\}\) denote the task-arrival indicator, where \(b_i(t)=1\) means that user \(i\) has an active task in slot \(t\).
The computation task generated by user $i$ at slot $t$ is 
\begin{equation}
\tau_i(t)=\{D_i(t),C_i(t),d_{task}^{\max}(t)\},
\end{equation}
where $D_i(t)$ is the input data size in bits, $C_i(t)$ is the required number of CPU cycles and $d_{task}^{\max}(t)$ is the task-completion deadline. For inactive users, i.e., $b_i(t)=0$, no computation workload is executed in the current slot.

Each user has a position \(x_i(t)\) and each edge server \(m\) has a fixed position \(x_m\). User positions vary over time according to a random walk process, while edge-server positions remain fixed. Therefore, the user-to-edge distances and nearest access edges are updated at each time slot. Location information has also been shown to affect MEC service availability and successful task offloading in beyond-5G systems \cite{11349385}. The distance between user \(i\) and edge server \(m\) is
\begin{equation}
d_{i,m}(t)=\|x_i(t)-x_m\|.
\end{equation}
Each user uploads through its nearest base station, referred to as the access edge site:
\begin{equation}
e_i^{\mathrm{acc}}(t)=
\arg\min_{m\in\mathcal{E}} d_{i,m}(t).
\end{equation}

\begin{figure}[!t]
    \centering
    \includegraphics[width=.95\columnwidth]{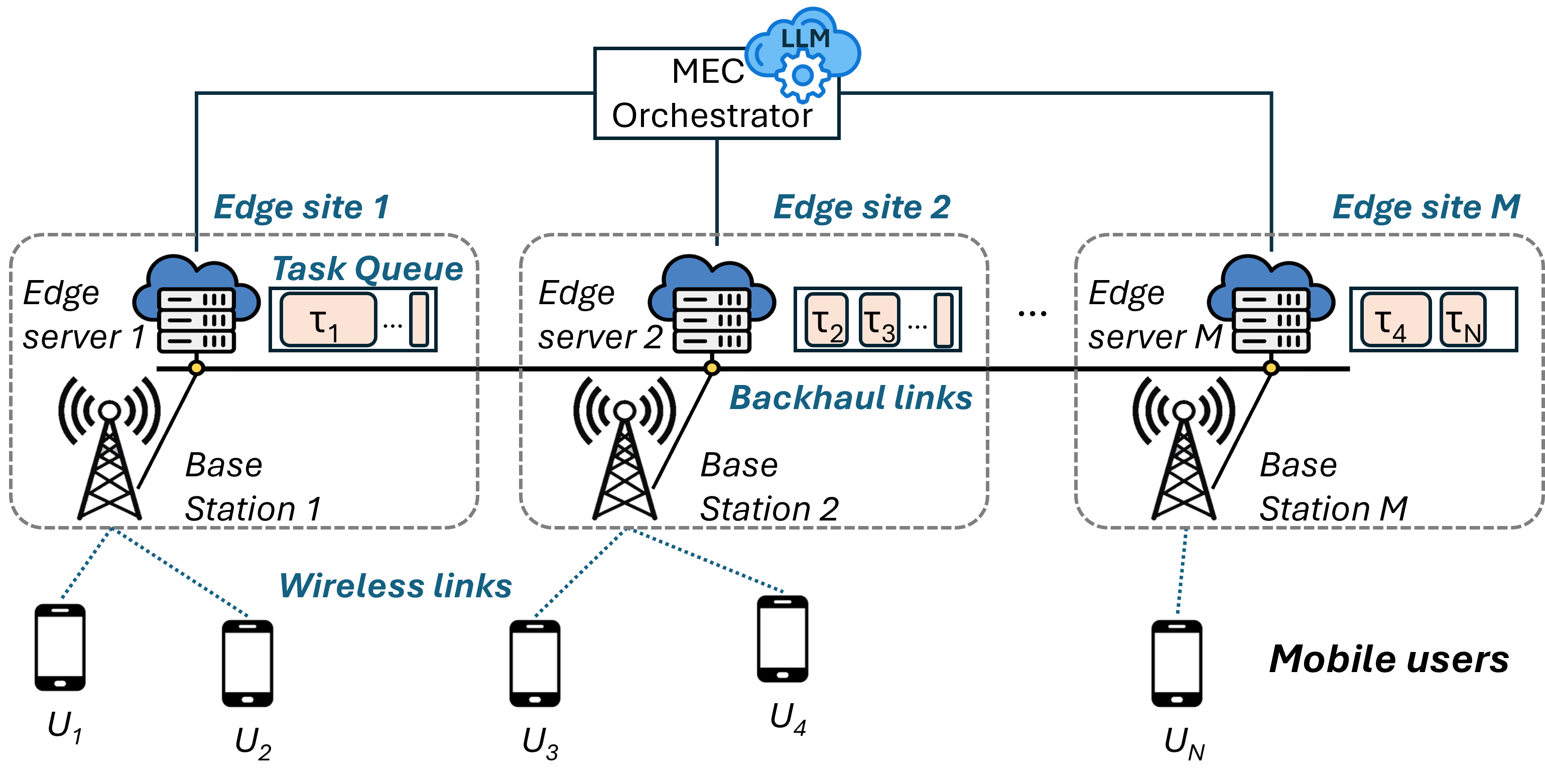}
    \caption{System model with wireless access, compute placement and LLM-assisted controller.}
    \label{fig:mec-system-model}
\end{figure}

\subsection{Wireless Transmission Model}

The wireless channel gain between user \(i\) and edge server \(m\) is modeled as
\begin{equation}
G_{i,m}(t)=\max\{d_{i,m}(t),1\}^{-\alpha},
\end{equation}
where \(\alpha\) is the path-loss exponent. Let \(P^{\mathrm{tx}}\) denote the transmit power and \(\sigma^2\) denote the noise power. The transmission rate between user \(i\) and edge server \(m\) is
\begin{equation}
R_i^{\mathrm{up}}(t)=
B_i(t)\log_2\left(1+\frac{P^{\mathrm{tx}}G_{i,m}(t)}{\sigma^2}\right).
\end{equation}
Only users that offload tasks consume uplink bandwidth. Let
\begin{equation}
\mathcal{U}^{\mathrm{acc}}_m(t)=
\{i\in\mathcal{U}: b_i(t)=1,\ e_i^{\mathrm{acc}}(t)=m,\ a_i(t)\neq 0\}
\end{equation}
be the set of active offloading users associated with access edge \(m\). With equal bandwidth sharing, the bandwidth allocated to user \(i\) is
\begin{equation}
B_i(t)=
\frac{B_{e_i^{\mathrm{acc}}(t)}}{
\max\{1,|\mathcal{U}^{\mathrm{acc}}_{e_i^{\mathrm{acc}}(t)}(t)|\}
}.
\end{equation}
Therefore, the uplink transmission delay is

\begin{equation}
T_i^{\mathrm{tx}}(t)=
\frac{D_i(t)}{R_i^{\mathrm{up}}(t)}.
\end{equation}

\subsection{Compute-Placement Action and Execution Latencies}

Once the task is uploaded through the nearest base station, the controller selects where the task will be executed. This separation captures MEC scenarios in which radio association is determined by proximity or signal quality, while computation may be routed to another edge server because of queue length, CPU capacity, or expected latency.
For each user \(i\), the controller selects a compute-placement action
\begin{equation}
a_i(t)\in\{0,1,\ldots,M\},
\end{equation}
where \(a_i(t)=0\) denotes local execution on the mobile device and \(a_i(t)=m\), \(m\in\mathcal{E}\), denotes execution at edge server \(m\). The action vector is
\begin{equation}
\mathbf{a}(t)=\left[a_1(t),a_2(t),\ldots,a_N(t)\right].
\end{equation}
Inactive users are assigned the null local action.

The latency of a task executed locally (on device) is
\begin{equation}
T_i^{\mathrm{loc}}(t)=
\frac{C_i(t)}{f^{\mathrm{loc}}},
\end{equation}
where \(f^{\mathrm{loc}}\) is the local CPU frequency.
If user \(i\)'s task is computed at edge server \(m\), the task is first uploaded to its access edge \(e_i^{\mathrm{acc}}(t)\). If the selected compute edge differs from the access edge, the task is forwarded over the backhaul. The backhaul forwarding delay is
\begin{equation}
T_{i,m}^{\mathrm{bh}}(t)=
\begin{cases}
0, & m=e_i^{\mathrm{acc}}(t),\\
\dfrac{D_i(t)}{R_{e_i^{\mathrm{acc}}(t),m}^{\mathrm{bh}}},
& m\neq e_i^{\mathrm{acc}}(t),
\end{cases}
\end{equation}
where \(R_{e_i^{\mathrm{acc}}(t),m}^{\mathrm{bh}}\) is the backhaul rate between the access edge and the selected compute edge.
Let \(Q_m(t)\) denote the queued workload at edge server \(m\), measured in CPU cycles, at the beginning of slot \(t\). The queueing delay for a newly assigned task is approximated as
\begin{equation}
T_{m}^{\mathrm{queue}}(t)=
\frac{Q_m(t)}{f_m^{\mathrm{edge}}},
\end{equation}
where \(f_m^{\mathrm{edge}}\) is the CPU capacity of edge server \(m\).
Let
\begin{equation}
\mathcal{U}^{\mathrm{cmp}}_m(t)=
\{i\in\mathcal{U}: b_i(t)=1,\ a_i(t)=m\}
\end{equation}
be the set of active users whose tasks are computed at edge server \(m\). The edge CPU is shared equally among these users, so the compute delay of user \(i\) at edge server \(m\) is
\begin{equation}
T_{i,m}^{\mathrm{edge}}(t)=
\frac{C_i(t)}
{f_m^{\mathrm{edge}}/\max\{1,|\mathcal{U}^{\mathrm{cmp}}_m(t)|\}}.
\end{equation}
Therefore, the total edge-offloading latency is
\begin{equation}
T_{i,m}^{\mathrm{off}}(t)=
T_i^{\mathrm{tx}}(t)
+T_{i,m}^{\mathrm{bh}}(t)
+T_m^{\mathrm{queue}}(t)
+T_{i,m}^{\mathrm{edge}}(t).
\end{equation}
The task-completion latency is then
\begin{equation}
\label{eq:task_latency}
T_i^{\mathrm{task}}(t)=
\begin{cases}
T_i^{\mathrm{loc}}(t), & a_i(t)=0,\\
T_{i,m}^{\mathrm{off}}(t), & a_i(t)=m,\ m\in\mathcal{E}.
\end{cases}
\end{equation}
Deadline-violation indicator is defined to show if the task completion latency exceeds an application-defined deadline, expressed as:
\begin{equation}
\label{eq:task_violation}
V_i(t)=
\mathbb{I}\left\{
T_i^{\mathrm{task}}(t)>d_{task}^{\max}
\right\}.
\end{equation}
After task execution, the edge queue evolves as
\begin{equation}
Q_m(t+1)=
\max\left\{
Q_m(t)-f_m^{\mathrm{edge}}\Delta t,0
\right\}
+
\sum_{i\in\mathcal{U}^{\mathrm{cmp}}_m(t)} C_i(t),
\end{equation}
where \(\Delta t\) is the slot duration.

\subsection{Controller Delay Breakdown}

LLM introduces a non-negligible decision latency which has not been considered in previous works. The controller latency consists of different factors such as, $T_{\mathrm{enc}}(t)$, the state-encoding time, $T_{\mathrm{model}}(t)$ the LLM inference time, $T_{\mathrm{parse}}(t)$ the output-parsing time, $T_{\mathrm{verify}}(t)$ the feasibility-verification time and $T_{\mathrm{repair}}(t)$ is the repair or fallback-generation time.
To account for this, we define $T_{\mathrm{ctrl}}(t)$ as the end-to-end wall-clock time required to produce an executable action:
\begin{equation}
T_{\mathrm{ctrl}}(t)=
T_{\mathrm{enc}}(t)
+T_{\mathrm{model}}(t)
+T_{\mathrm{parse}}(t)
+T_{\mathrm{verify}}(t)
+T_{\mathrm{repair}}(t).
\end{equation}

\subsection{Problem Formulation}

The objective is to design an offloading policy $\pi$ that selects valid compute-placement actions in order to reduce task latency \eqref{eq:task_latency} and task-deadline violations \eqref{eq:task_violation}, while also satisfying the controller delay constraint. The optimization problem is formulated as
\begin{equation}
\min_{\pi}
\mathbb{E}
\left[
\sum_{t=1}^{T}
\sum_{i=1}^{N}
b_i(t)
\left(
\omega_T T_i^{\mathrm{task}}(t)
+\omega_V V_i(t)
\right)
\right],
\end{equation}
subject to

\begin{equation}
T_{\mathrm{ctrl}}(t)\leq d_{\mathrm{ctrl}}^{\max},
\quad \forall t,
\end{equation}
\begin{equation}
a_i(t)\in\{0,1,\ldots,M\},
\quad \forall i,t.
\end{equation}
Here, $\omega_T$ and $\omega_V$ are non-negative weighting coefficients for task latency and deadline violation respectively.

\section{Deadline-Aware LLM-Assisted Offloading Framework}

At each time slot, the MEC state is encoded into a structured message comprising four blocks: \emph{task}, including active users, task size, CPU cycles and task deadline; \emph{network}, including the access and candidate edge servers and bandwidth/backhaul information; \emph{compute}, including the local CPU, edge CPU capacities and queue states; and \emph{decision}, specifying the allowed actions, objective, constraints and required JSON output. The encoded state is then passed to the controller, which then generates a candidate compute-placement action. If the generated output is feasible and arrives timely enough to satisfy the deadline constraint, the LLM action is executed. Otherwise, the framework replaces it with a greedy latency-based fallback action, described in the next subsections.

\subsection{Prompt-only LLM Controller}

The prompt-only controller uses a pretrained LLM without task-specific fine-tuning. At each time slot, the MEC state is converted into a compact textual prompt. The LLM is then instructed to select one compute-placement action for each active user and to return only a valid JSON object.
The prompt-only controller tests whether a general-purpose LLM can directly interpret structured MEC state information and generate usable compute-placement decisions. However, as the model is not trained specifically for this task, it may produce formatting errors, infeasible actions, or responses that exceed the controller deadline.

\subsection{Fine-Tuned LLM Controller}

The second controller uses supervised fine-tuning (SFT) to specialize the LLM for deadline-aware MEC task offloading. The training dataset consists of state-action pairs generated by the Oracle policy, which evaluates local execution and all feasible edge-execution options for joint action space before selecting the action with the lowest estimated completion latency. Although the Oracle policy provides high-quality supervision, its computational complexity, analyzed later, precludes latency-sensitive deployment.

The training dataset is generated from simulated MEC states spanning multiple time slots, mobility conditions, task-arrival patterns and queue states, and is divided into training, validation and test subsets.
Each sample is formatted as an instruction-response pair, where the input encodes the MEC state and the target output is the Oracle-generated action vector in JSON format.
The model is fine-tuned for a small number of epochs using supervised learning. To reduce training cost, parameter-efficient fine-tuning with LoRA adapters can be employed while preserving the base model.

\subsection{Controller Deadline and On-Time Response Evaluation}

The proposed framework evaluates controllers under the same deadline constraint. Since LLM inference introduces non-negligible delay, the controller response must be produced before a predefined control deadline in order to be used for task execution.
The controller must satisfy the decision deadline:
\begin{equation}
T_{\mathrm{ctrl}}(t) \leq d^{\max}_{\mathrm{ctrl}},
\end{equation}
where $d^{\max}_{\mathrm{ctrl}}$ is the maximum allowed controller response time, considering the fallback policy generation time. If the LLM response is available before this deadline, the LLM-generated action is executed. Otherwise, the framework switches to a fallback action to avoid delaying task execution. The executed action is therefore given by
\begin{equation}
a^{\mathrm{exec}}(t)=
\begin{cases}
a^{\mathrm{LLM}}(t), & T_{\mathrm{ctrl}}(t) \leq d^{\max}_{\mathrm{ctrl}}, \\
a^{\mathrm{fb}}(t), & \text{otherwise},
\end{cases}
\end{equation}
where $a^{\mathrm{LLM}}(t)$ is the action generated by the LLM controller and $a^{\mathrm{fb}}(t)$ is the fallback action. The fallback action is selected using a greedy latency-based policy.
To evaluate whether the LLM controller is practically usable in a delay-constrained MEC setting, we define the raw LLM on-time rate as

\begin{equation}
\eta_{\mathrm{on-time}}^{\mathrm{LLM}}
=
\frac{1}{T}\sum_{t=1}^{T}
\mathbb{I}\left\{
T_{\mathrm{ctrl}}(t)\leq d_{\mathrm{ctrl}}^{\max}
\right\}.
\end{equation}
This metric measures the fraction of time slots in which the LLM controller produces its response before the control deadline. We also report the controller deadline-miss rate,
\begin{equation}
\eta_{\mathrm{miss}}
=
\frac{1}{T}
\sum_{t=1}^{T}
\mathbb{I}
\left\{
T_{\mathrm{ctrl}}(t) > d^{\max}_{\mathrm{ctrl}}
\right\},
\end{equation}
and the fallback-usage rate,
\begin{equation}
\eta_{\mathrm{fb}}
=
\frac{1}{T}
\sum_{t=1}^{T}
\mathbb{I}
\left\{
a^{\mathrm{exec}}(t)=a^{\mathrm{fb}}(t)
\right\}.
\end{equation}
Algorithm~1 summarizes the time-constrained execution procedure used by the controllers.

\begin{algorithm}[t]
\caption{Deadline-aware LLM-Assisted MEC Offloading}
\label{alg:deadline_aware_llm}
\begin{algorithmic}[1]
\Require MEC state $s(t)$, controller deadline $d^{\max}_{\mathrm{ctrl}}$, LLM controller type $\ell \in \{L_1,L_2\}$
\Ensure Executed action $a^{\mathrm{exec}}(t)$
\State Encode $s(t)$ as LLM input.
\State Query the selected LLM controller $\ell$ with timeout $d^{\max}_{\mathrm{ctrl}}$.
\If{a valid and feasible LLM action $a^{\mathrm{LLM}}(t)$ is received before timeout}
    \State $a^{\mathrm{exec}}(t) \leftarrow a^{\mathrm{LLM}}(t)$
\Else
    \State Generate fallback action $a^{\mathrm{fb}}(t)$.
    \State $a^{\mathrm{exec}}(t) \leftarrow a^{\mathrm{fb}}(t)$
\EndIf
\State Execute $a^{\mathrm{exec}}(t)$ and update the MEC state.
\State Discard any late LLM response for slot $t$.
\end{algorithmic}
\end{algorithm}

\section{Results and Discussion}

\label{sec:results}

We evaluate the proposed framework using a time-slotted MEC simulator. Users are initialized uniformly at random in a $500 \times 500$ m$^{2}$ area and move according to a bounded random-walk model. At each time slot, users are associated to the nearest base station, while the controller selects the compute-placement action. Active tasks arrive according to a Bernoulli process with probability $p_{\mathrm{task}}$. The main simulation parameters are summarized in Table~\ref{tab:simulation_parameters}.

The proposed LLM-assisted controllers are denoted in the plots as L1 and L2, corresponding to prompt-only and fine-tuned respectively, and are evaluated with and without the deadline-aware safety layer. The LLM controllers are also compared with two conventional MEC baselines: i) the Greedy policy, selecting the lowest estimated-latency action for each active task, also acting as the fallback policy, and ii) the Exact Oracle, exhaustively evaluating the joint action space. 
We report both task-level and controller-level metrics. Experiments were run on Ubuntu 22.04.5 LTS with an Intel Core i7-12700KF CPU, 31~GiB RAM and an NVIDIA GeForce RTX 4080 SUPER GPU. LLM inference was performed using Ollama 0.24.0 with Qwen3-4B-based models.

\begin{table}[t]
\centering
\caption{Simulation parameters.}
\label{tab:simulation_parameters}
\scriptsize
\begin{tabular}{|p{0.42\columnwidth}|p{0.48\columnwidth}|}
\hline
\textbf{Parameter} & \textbf{Value} \tabularnewline
\hline
Number of users, $N$ & $5$, $10$, $15$, $20$ \tabularnewline
\hline
Number of edge servers, $M$ & $3$, $5$, $7$, $10$ \tabularnewline
\hline
Slot duration, $\Delta t$ & $0.1$ s \tabularnewline
\hline
Simulation area & $500 \times 500$ m$^{2}$ \tabularnewline
\hline
Task-arrival probability, $p_{\mathrm{task}}$ & $0.1$, $0.2$, $0.3$, $0.4$ \tabularnewline
\hline
Task size, $D_i(t)$ & Uniform in $[1,5]$ Mbit \tabularnewline
\hline
CPU-cycle demand, $C_i(t)$ & $[1,5]$ Gcycles \tabularnewline
\hline
Task deadline, $d_{\mathrm{task}}^{\max}$ & $1.0$ s \tabularnewline
\hline
Local CPU frequency, $f^{\mathrm{loc}}$ & $2$ GHz \tabularnewline
\hline
Edge CPU capacity, $f_m^{\mathrm{edge}}$ & $20$, $30$, or $40$ GHz \tabularnewline
\hline
Wireless bandwidth, $B_m$ & $10$ MHz per edge server \tabularnewline
\hline
Backhaul rate, $R^{\mathrm{bh}}$ & $1$ Gbit/s \tabularnewline
\hline
Transmit power, $P^{\mathrm{tx}}$ & $0.2$ W \tabularnewline
\hline
Noise power, $\sigma^{2}$ & $10^{-13}$ W \tabularnewline
\hline
Path-loss exponent, $\alpha$ & $3.0$ \tabularnewline
\hline
LLM decoding & Temperature $0$; max output $256$ tokens \tabularnewline
\hline
\end{tabular}
\end{table}

\subsection{Controller Runtime and Deadline Awareness}

This section evaluates the MEC controller performance, comparing LLM-driven approaches with conventional baselines. As the L1 and L2 LLM controllers achieve nearly identical results, they are represented by a single curve in the following figures.
Fig.~\ref{fig:runtime_vs_complexity} compares the controllers' runtimes as decision complexity increases. For a slot with $N_{\mathrm{act}}(t)$ active users, the expected decision complexity is proportional to $Np_{\mathrm{task}}\log_{10}(M+1)$. The plot shows that for larger network configurations, controller time will be a limiting factor, a sample turning point for network sizes being $N=9$ users, $M=5$ edge sites and $p_{\mathrm{task}}=0.4$. The runtime growth highlights the need for a controller with high quality decision, which also considers deadlines for the decision generation.

\begin{figure}[t]
    \centering
    \includegraphics[width=0.70\linewidth]{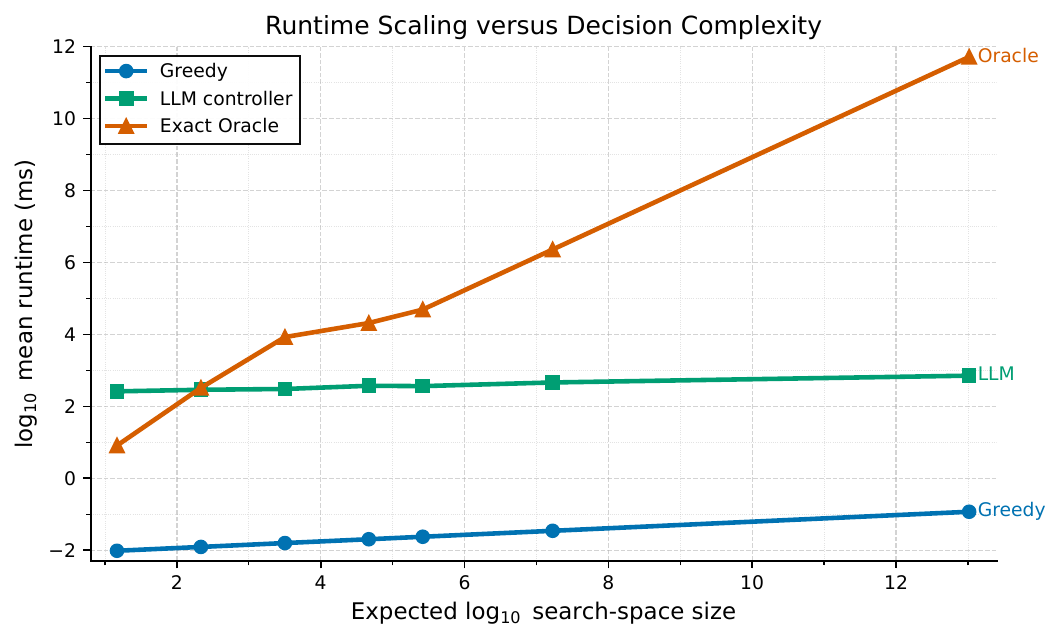}
    \caption{Mean runtime scaling of controllers versus expected search-space size, both in logarithmic scales.}
    \label{fig:runtime_vs_complexity}
\end{figure}

\begin{figure}[t]
    \centering
    \includegraphics[width=0.70\linewidth]{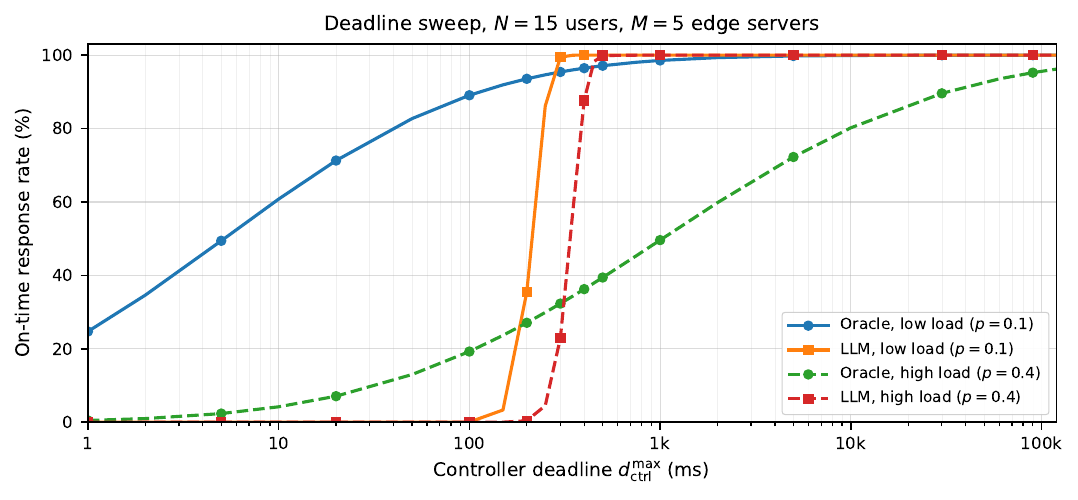}
    \caption{Controller-deadline sweep for low-load and high-load MEC scenarios with $N=15$ users and $M=5$ edge servers.}
    \label{fig:controller_deadline_sweep}
\end{figure}

Fig.~\ref{fig:controller_deadline_sweep} shows the on-time response rate under different controller deadlines, for both low-load and high-load scenarios. 
For a small network configuration the Oracle might be deployable, but as the network size grows, controller latency becomes non-negligible and the proposed deadline-aware LLM framework becomes more dependable.
The deadline sweep shows that controller usability depends strongly on the allowed response time: a controller that generates good quality policies may be impractical if it frequently misses tight deadlines. For example, for controller deadline of $300~\mathrm{ms}$, in the high load scenario, only around $20$\% of LLM responses arrive on time, so most decisions must fall back to the Greedy policy.

Table~\ref{tab:l1_latency_breakdown_15_5_03} reports the controller-latency breakdown for the scenario with $N=15$, $M=5$ and $p_{\mathrm{task}}=0.3$. The results indicate that LLM inference is the dominant component of latency, while the others only add a minor overhead. This shows that the main deployment bottleneck is the LLM inference time, motivating the need to develop delay-aware policies.

\begin{table}[t]
\centering
\caption{Latency breakdown for the selected scenario. }
\label{tab:l1_latency_breakdown_15_5_03}
\begin{tabular}{lcc}
\hline
\textbf{Component} & \textbf{Mean latency (ms)} & \textbf{p95 latency (ms)} \\
\hline
$T_{\mathrm{enc}}$ Encoding & 0.106 & 0.178 \\
$T_{\mathrm{model}}$ LLM inference & 303.577 & 408.203 \\
$T_{\mathrm{parse}}$ Parsing & 0.045 & 0.064 \\
$T_{\mathrm{verify}}$ Verification & 0.055 & 0.074 \\
$T_{\mathrm{fallback}}$ Repair \& Fallback & 0.0159 & 0.0245 \\
\hline
$T_{\mathrm{ctrl}}$ Total & \textbf{303.790} & \textbf{408.535} \\
\hline
\end{tabular}
\end{table}

\subsection{Task-Level Performance}

\begin{figure}[t]
    \centering
    \includegraphics[width=0.8\linewidth]{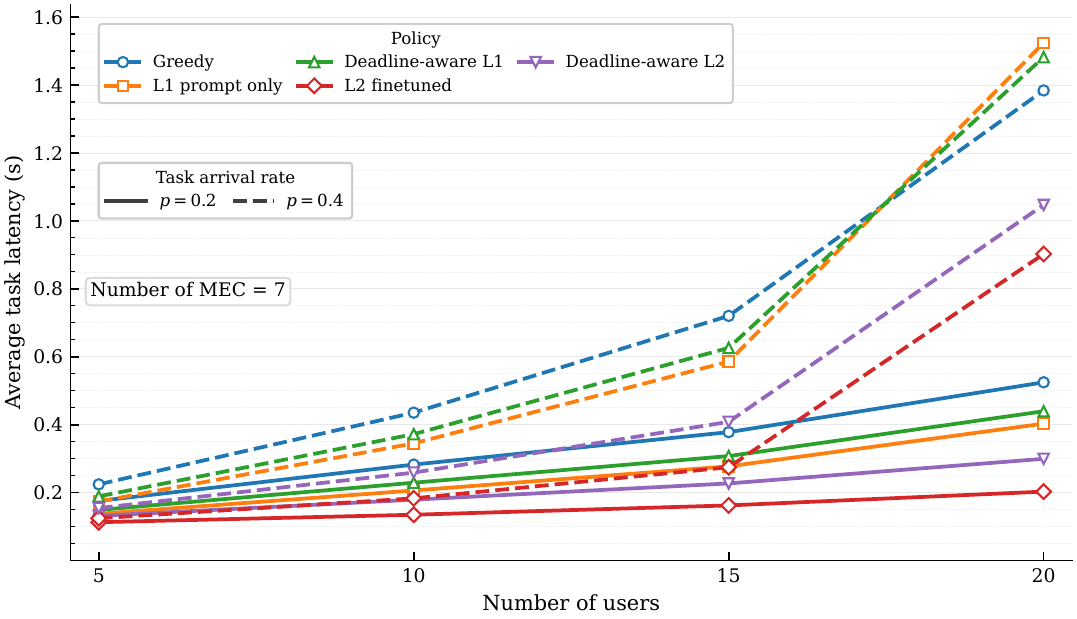}
    \caption{Average task latency versus number of users for a fixed number of MEC servers.}
    \label{fig:latency_user_sweep_mec7}
\end{figure}

\begin{figure}[t]
    \centering
    \includegraphics[width=0.8\linewidth]{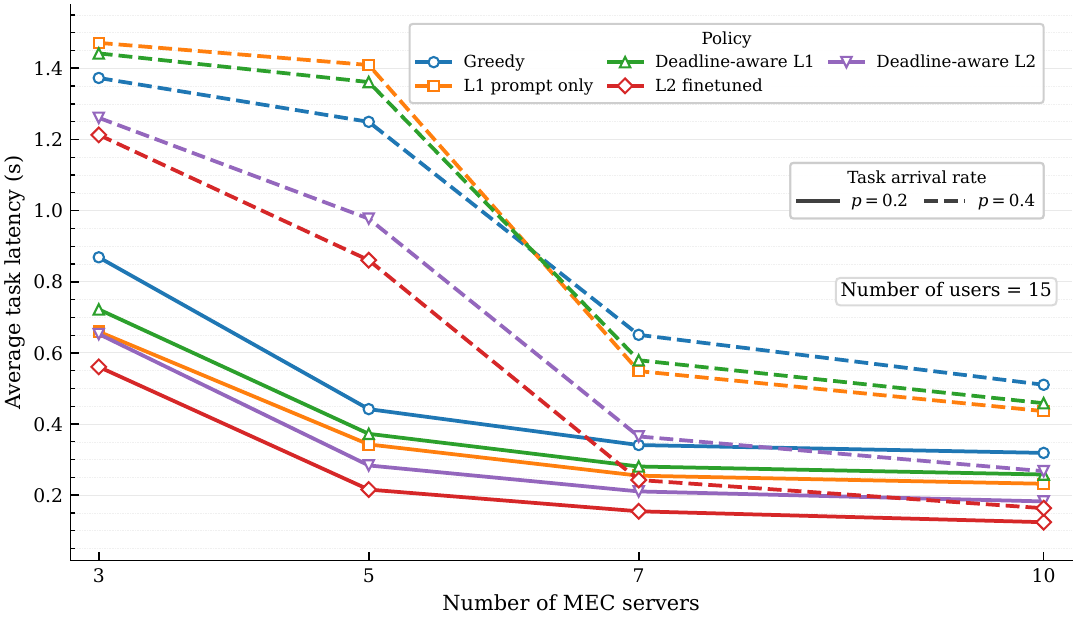}

    \caption{Average task latency versus the number of MEC servers for a fixed number of users.}
    \label{fig:latency_mec_sweep_u15}
\end{figure}

\begin{figure}[t]
    \centering

    \includegraphics[width=0.7\linewidth]{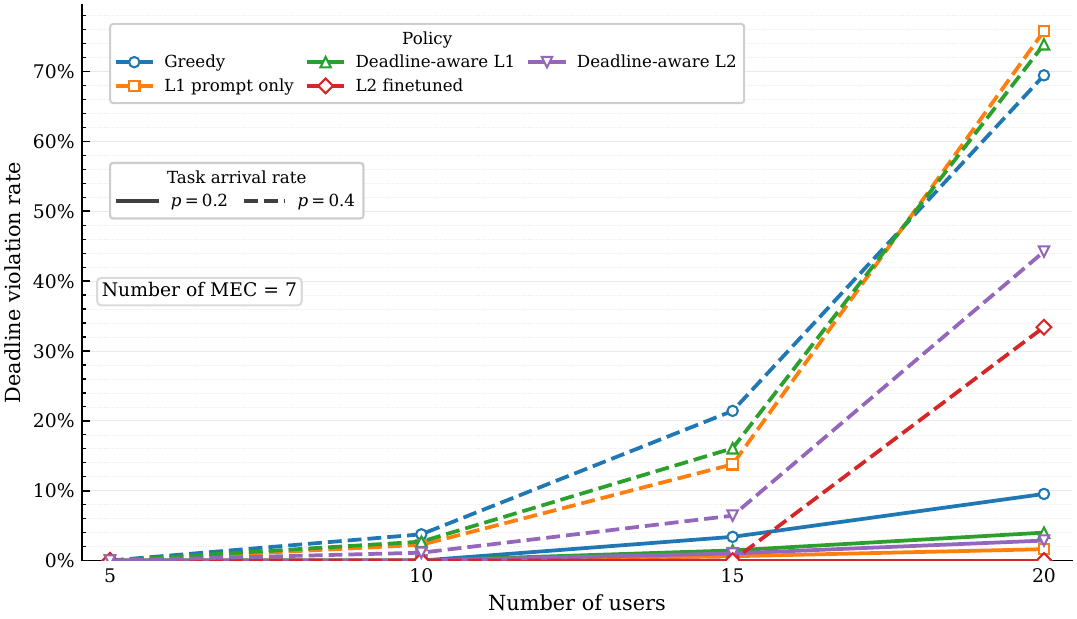}

    \caption{Deadline violation rate versus the number of users for a fixed number of MEC servers.}
    \label{fig:deadline_violation_user_sweep_mec7}
\end{figure}

\begin{figure}[t]
    \centering
    \includegraphics[width=0.7\linewidth]{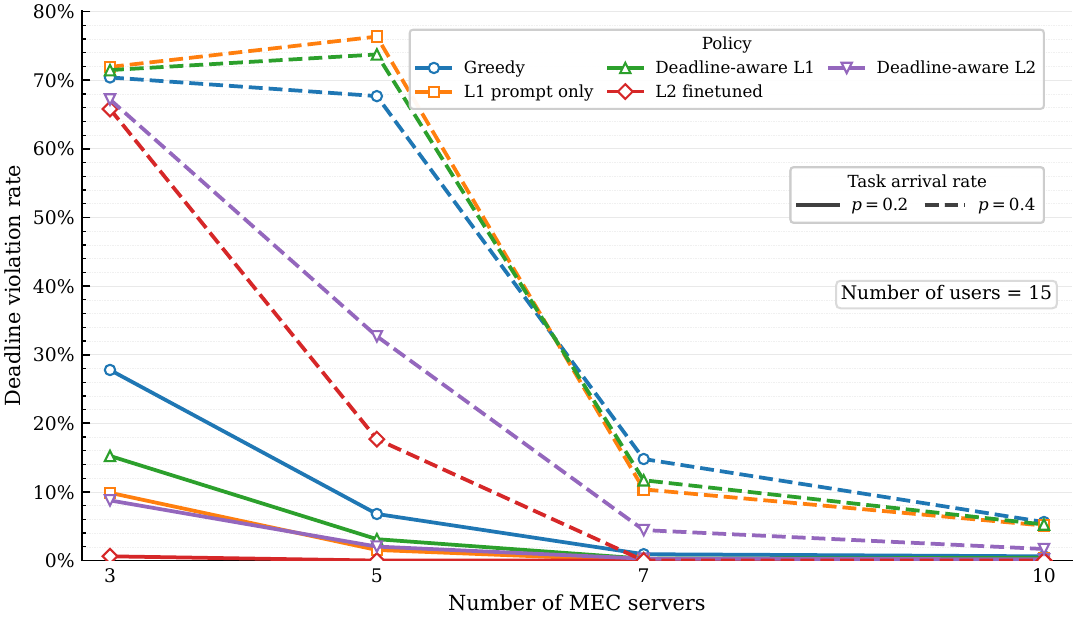}

    \caption{Deadline violation rate versus the number of MEC servers for a fixed number of users.}
    \label{fig:deadline_violation_mec_sweep_u15}
\end{figure}

Average task latency is shown in Figs.~\ref{fig:latency_user_sweep_mec7} and~\ref{fig:latency_mec_sweep_u15}, while task-deadline violation rate is shown in Figs.~\ref{fig:deadline_violation_user_sweep_mec7} and~\ref{fig:deadline_violation_mec_sweep_u15}. Unlike the controller-runtime evaluation, where L1 and L2 exhibit negligible differences, these metrics evaluate the quality of the executed compute-placement decisions and therefore highlight the impact of the generated policies. Overall, the fine-tuned controller, L2, provides the best task-level performance among the LLM-based policies, reducing both average latency and deadline violations compared with the prompt-only L1 controller and the Greedy baseline. This shows that fine-tuning helps the LLM learn better offloading decisions instead of only relying on prompt-based reasoning.

As expected, increasing the number of users increases contention for wireless and computing resources, which raises both average latency and deadline violations. Increasing the number of MEC servers generally reduces latency by providing more compute-placement options. However, the deadline-violation rate does not always follow the average latency exactly, because it depends on whether individual task latencies exceed the task deadline. Therefore, Figs.~\ref{fig:deadline_violation_user_sweep_mec7} and~\ref{fig:deadline_violation_mec_sweep_u15} are useful because they show the tail effect of the policies with respect to the application deadline.

\begin{figure}[t]
    \centering
    \includegraphics[width=0.7\linewidth]{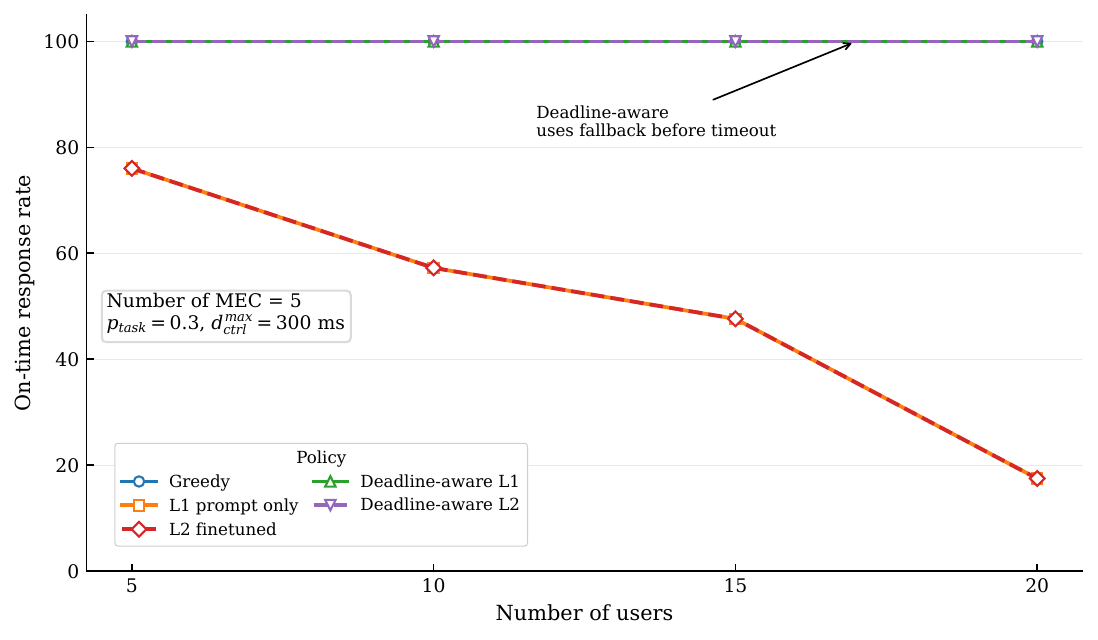}
    \caption{On-time response rate versus the number of users. }
    \label{fig:on_time_policy_comparison}
\end{figure}

These results also show the tradeoff between deadline-agnostic and deadline-aware LLM control. 
While Figs.~\ref{fig:latency_user_sweep_mec7}--\ref{fig:deadline_violation_mec_sweep_u15} report task latency and task deadline violations after executing the selected compute-placement action, Fig.~\ref{fig:on_time_policy_comparison} evaluates controller-level timeliness by measuring whether the LLM decision is produced before $d_{\mathrm{ctrl}}^{\max}$.
deadline-agnostic L2 can generate better task-level decisions, but these decisions are useful only if the controller response arrives before the controller deadline. The plot captures this effect by reporting controller on-time response rate. As the number of users increases, deadline-agnostic LLM controllers become less reliable in time, while the deadline-aware versions preserve timely execution by falling back to the Greedy policy when the LLM response is late. Therefore, the deadline-aware LLM framework trades part of the LLM decision quality for real-time deployability.

\section{Conclusion and Future Work}

This paper presented a deadline-aware LLM-assisted MEC task offloading framework that explicitly incorporates controller response time into the orchestration loop. The framework addresses the challenge of generating LLM-based offloading decisions for delay-sensitive MEC applications. To enable practical deployment, prompt-only and fine-tuned LLM controllers were integrated with a runtime safety layer, performing feasibility verification and fallback execution.
Simulation results show that controller latency is critical for practical LLM-assisted MEC offloading. The fine-tuned controller improves task-level performance and structured-output reliability compared with the prompt-only controller, while the deadline-aware wrapper prevents late or invalid LLM responses from delaying task execution. As the controller deadline becomes tighter, fallback usage increases, allowing the system to preserve timely orchestration even when LLM inference exceeds the control budget.
Future work will extend the evaluation to adaptive controller selection strategies that switch between LLM-based and lightweight fallback policies according to load, deadline tightness and expected inference latency.

\section*{Acknowledgment}

This work received funding from EU MSCA ELIXIRION (Horizon Europe, GA 101120135) and  FORGE (PID2024-159535OB-I00 by MICIU /AEI /10.13039/501100011033 / FEDER, UE). The work by Mario Garcia-Lozano was supported in part by Grants PID2022-142105OB-I00 and PID2025-176268OB-I00, funded by MICIU/AEI/10.13039/501100011033 and by ERDF/EU.


\bibliographystyle{IEEEtran}
\bibliography{references}

\end{document}